\documentclass[letter,twocolumn]{jpsj3}
\usepackage{bm}

\usepackage[dvipsnames]{xcolor}
\usepackage{ulem}

\title{Shear Softening Reveals Hidden Quadrupolar Fluctuations in an Antiferromagnet without Structural Symmetry Breaking}
\author{Satoru Hayami and Rikuto Oiwa}
\inst{Graduate School of Science, Hokkaido University, Sapporo 060-0810, Japan}
\abst{
We demonstrate that shear elasticity can probe hidden quadrupolar fluctuations in a two-sublattice $XY$-spin antiferromagnet without lowering the structural point-group symmetry. 
Antiferromagnetic order couples transverse staggered fluctuations to a uniform composite response with electric-quadrupole symmetry. 
Monte Carlo simulations show that this response grows with decreasing easy-axis anisotropy while the primary order remains robust. 
A magnetic field enhances or suppresses the response when applied parallel or perpendicular to the ordered moments, respectively. 
We establish a quantitative relation between the transverse staggered magnetic susceptibility and shear-elastic softening, providing a route to detecting hidden quadrupolar fluctuations without independent quadrupolar order.
}
\begin{document}
\maketitle

Multipolar degrees of freedom provide a language for electronic order beyond magnetic dipoles~\cite{Kusunose_JPSJ.77.064710,kuramoto2008electronic,kuramoto2009multipole,Santini_RevModPhys.81.807, suzuki2018first}. 
Their interactions can support quadrupolar phases and field-dependent order~\cite{Chen_PhysRevLett.27.1383,shiina1997magnetic}, as illustrated by Pr-based compounds~\cite{Onimaru_PhysRevLett.94.197201,Onimaru_PhysRevLett.106.177001,Ishii_doi:10.1143/JPSJ.80.093601,sakai2011kondo} and resonant-scattering studies of antiferroquadrupolar structures~\cite{Hirota_PhysRevLett.84.2706,McMorrow_PhysRevLett.87.057201,Walker_PhysRevLett.97.137203}. 
Yet a static multipolar order parameter is not the only object of interest. 
A symmetry-resolved susceptibility can reveal fluctuations even when the corresponding equilibrium order parameter vanishes, as demonstrated by elastic, elastoresistive, and Raman probes of electronic nematicity~\cite{Fernandes_PhysRevLett.105.157003,chu2012divergent,Bohmer2014Shear,Gallais2013Nematic}.
Such measurements extend the search for multipolar physics beyond static symmetry breaking to fluctuations that remain hidden in the equilibrium structure.

Elasticity is particularly suitable for probing multipolar fluctuations because strain couples to time-reversal-even electronic operators.
Quadrupole--strain coupling underlies elastic anomalies in rare-earth systems~\cite{nakamura1994quadrupole,Sera_doi:10.1143/JPSJ.66.3957,Lingg_PhysRevB.60.R8430,Goto_PhysRevB.69.180511}, while elastic and magnetostrictive measurements probe multipolar correlations in magnetically ordered and hidden-order phases~\cite{Yanagisawa_PhysRevB.97.155137,Wartenbe_PhysRevB.99.235101,patri2019unveiling,Yanagisawa_PhysRevLett.126.157201}.
Similar connections between shear response and electronic nematicity have been explored in iron-based superconductors~\cite{Fernandes_PhysRevLett.105.157003,Fang_PhysRevB.77.224509,fradkin2010nematic,Goto_JPSJ.80.073702,Fernandes2013Scaling,fernandes2014drives}.
Elastic softening can thus reveal fluctuations without a static order parameter or spontaneous distortion.
This motivates our study of antiferromagnets in which exchange stabilizes magnetic order while weaker anisotropy controls its orientation~\cite{Bogdanov2007}.

Local order and macroscopic symmetry must be distinguished.
Multipole classifications connect microscopic operators, magnetic structures, and macroscopic responses~\cite{Hayami_PhysRevB.98.165110,Watanabe_PhysRevB.98.245129,kusunose2022generalization,Kusunose_PhysRevB.107.195118,hayami2024unified,oiwa2025symmetry,Seemann_PhysRevB.92.155138,hayami2016emergent,Suzuki_PhysRevB.95.094406,Yatsushiro_PhysRevB.104.054412,ogawa2026spin}.
Studies of local parity mixing~\cite{zhang2014hidden,Hayami_PhysRevB.90.081115,Hayami_doi:10.7566/JPSJ.84.064717,hitomi2016electric,ryoo2017hidden}, locally noncentrosymmetric antiferromagnets~\cite{sakhnenko2012magnetoelectric,PhysRevLett.113.157201,Yanase_JPSJ.83.014703}, and staggered multipolar order~\cite{hitomi2014electric,Hayami_doi:10.7566/JPSJ.85.053705,Hayami_PhysRevB.97.024414,Yanagi_PhysRevB.97.020404} highlight the distinction between local and global symmetries.
Multipolar order also influences electronic band structures and transport~\cite{Hayami_PhysRevB.98.165110,Yatsushiro_PhysRevB.105.155157,Hayami_PhysRevB.106.024405,Kirikoshi_PhysRevB.107.155109}.
Here, we focus on uniform quadrupolar fluctuations without static order in the same symmetry channel.

In this Letter, we show that transverse antiferromagnetic fluctuations generate a uniform response with electric-quadrupole symmetry.
At zero field, the ordered state preserves the structural point-group constraints on uniform time-even responses through combined symmetry operations~\cite{PerezMato2024MagneticStructures,Mong2010AFTI}.
We establish the connection between transverse fluctuations and shear-elastic softening and demonstrate its enhancement (suppression) by magnetic fields parallel (perpendicular) to the ordered moments.

\begin{figure}[t]
\centering
\includegraphics[width=\columnwidth]{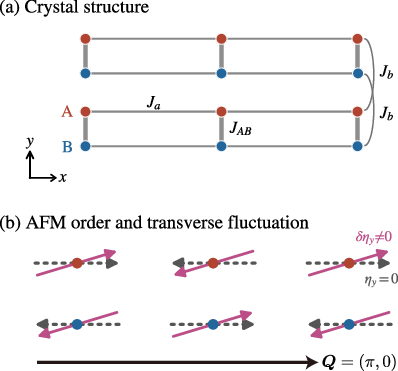}
\caption{(Color online) 
(a) Crystal structure: a rectangular lattice with two equivalent sites, A and B, per unit cell and structural point group $D_{2{\rm h}}$.
(b) The $x$-oriented antiferromagnetic ground state (gray dashed arrows) and a collective transverse fluctuation (tilted magenta solid arrows).
Spins within each A--B pair and on neighboring sites along $x$ remain antiparallel, while the local products $S^xS^y$ acquire the same sign.
}
\label{fig:model}
\end{figure}

Let us consider classical unit $XY$ spins ${\bm S}_{\mu,{\bm R}}=(\cos\theta_{\mu,{\bm R}},\sin\theta_{\mu,{\bm R}})$ on the structure under the $D_{\rm 2h}$ symmetry in Fig.~\ref{fig:model}(a), with
\begin{align}
{\cal H}_0={}&J_a\sum_{{\bm R},\mu}{\bm S}_{\mu,{\bm R}}\cdot{\bm S}_{\mu,{\bm R}+\hat x}
+J_b\sum_{{\bm R},\mu}{\bm S}_{\mu,{\bm R}}\cdot{\bm S}_{\mu,{\bm R}+\hat y}\nonumber\\
&+J_{{\rm AB}}\sum_{\bm R}{\bm S}_{{\rm A},{\bm R}}\cdot{\bm S}_{{\rm B},{\bm R}}
+D\sum_{{\bm R},\mu}(S^y_{\mu,{\bm R}})^2\nonumber\\
&-\sum_{{\bm R},\mu}{\bm H}\cdot{\bm S}_{\mu,{\bm R}}, 
\label{eq:H}
\end{align}
where $\mu = {\rm A}, {\rm B}$ and $\bm{R}$ denote the sublattice and unit-cell indices, respectively. 
The first three terms represent the exchange interactions, the fourth term represents the magnetic anisotropy, and the last term represents the coupling to the external magnetic field.
For $J_a,J_{\rm AB},D>0$ and $J_b<0$, the zero-field ground state has ${\bm Q}=(\pi,0)$ and antiparallel moments along $x$ at the A and B sublattices. 
With $N$ unit cells and $\sigma_{\bm R}=(-1)^{R_x}$, the staggered components are
\begin{equation}
\eta_\alpha=\frac{1}{2N}\sum_{\bm R}\sigma_{\bm R}(S^\alpha_{{\rm A},{\bm R}}-S^\alpha_{{\rm B},{\bm R}}),\quad\alpha=x,y.
\label{eq:eta}
\end{equation}
The order parameter corresponds to $\eta_x$, whereas the transverse mode $\eta_y$ rotates this N\'eel vector; it is not an optical canting mode [Fig.~\ref{fig:model}(b)].

With the unit-cell origin at the midpoint of the two sites ${\bm r}_{\rm A,B}=(0,\pm d)$, the sublattice-odd basis
transforms as ${\rm B}_{2u}$ under $D_{2{\rm h}}$.
The axial-vector components transform as $S^x\sim{\rm B}_{3g}$ and $S^y\sim{\rm B}_{2g}$.
Point-group operations about this origin map $R_x$ to $\pm R_x$, leaving $\sigma_{\bm R}=(-1)^{R_x}$ unchanged. 
We therefore obtain
\begin{equation}
\eta_x\sim{\rm B}_{1u},\qquad
\eta_y\sim{\rm A}_u,\qquad
\eta_x\eta_y\sim{\rm B}_{1g}.
\label{eq:symmetry}
\end{equation}
Translation by $\hat{x}$ and time reversal each reverse both staggered components, leaving their product invariant.
In the collinear state, any parent point-group operation reversing $\eta_x$ is restored by combining it with this translation.
Thus, uniform time-even responses retain the parent point-group constraints.
Since $\eta_x^2\sim{\rm A}_g$, the magnetic order allows normal magnetostriction but does not itself induce the ${\rm B}_{1g}$ shear distortion.

The fluctuating product $\eta_x\delta\eta_y$, however, transforms as ${\rm B}_{1g}$, the symmetry channel shared by the electric quadrupole $Q_{xy}$ and the shear strain $\epsilon_{xy}$.
Writing $S_i^x\simeq s_i\eta_x$ and $\delta S_i^y\simeq s_i\delta\eta_y$, where $s_i=\pm1$
specifies the staggered pattern, gives $\delta(S_i^xS_i^y)\simeq\eta_x\delta\eta_y$.
The two staggered signs thus cancel, so the sublattice contributions add in the uniform quadrupolar channel.
In the unstrained, symmetry-preserving ensemble, this composite has zero mean but a finite variance.
Shear elasticity can therefore probe quadrupolar fluctuations even in the absence of a static shear distortion.

The local origin of this coupling follows from the magnetic site symmetry.
For the ideal sites in Fig.~\ref{fig:model}, the reflections $m_x$ and $m_z$ leave each site fixed.
An ordered axial moment along $x$ preserves $m_x$, whereas $m_z$ is retained only in combination with time reversal $\mathcal{T}$.
Under the surviving operations $m_x$ and $m_z\mathcal{T}$, the transverse spin fluctuation $\delta S^y$ and the electric quadrupole $Q_{xy}$ transform identically, allowing them to mix in the ordered state.
Both remain odd under $m_x$, so this mixing does not require a static quadrupole.
The mixing coefficient changes sign with the local ordered moment: a uniform shear therefore induces opposite transverse responses on oppositely polarized sites, while their contributions to the elastic
softening add. 
Antiferromagnetic order can thus enable a uniform, time-even elastic probe to detect staggered transverse fluctuations.

We represent the quadrupolar symmetry channel by the spin composite $O_{xy}=\sum_{\bm R}\sum_{\mu={\rm A},{\rm B}} S_{\mu,{\bm R}}^xS_{\mu,{\bm R}}^y$.
For a uniform engineering shear strain $\epsilon_{xy}=2u_{xy}=\partial_xu_y+\partial_yu_x$, where ${\bm u}=(u_x, u_y)$ is the displacement field and $u_{xy}$ is the corresponding strain-tensor component, the elastic and magnetoelastic contributions are
\begin{equation}
{\cal H}_{\rm el+ME}
=\frac{Nv_0c_{66}^{(0)}}{2}\epsilon_{xy}^2
-g\epsilon_{xy}O_{xy},
\label{eq:ME}
\end{equation}
where $v_0$ is the volume per unit cell, $c_{66}^{(0)}$ is the bare shear modulus, and $g$ is the effective magnetoelastic coupling constant.
With the spins in thermal equilibrium at fixed strain, the curvature of the free energy $F$ gives the static shear modulus:
\begin{align}
c_{66}
&=\left.\frac{1}{Nv_0}
\frac{\partial^2F}{\partial\epsilon_{xy}^2}
\right|_{\epsilon_{xy}=0}
=c_{66}^{(0)}-\frac{g^2}{v_0}\chi_Q,
\label{eq:elastic}\\
\chi_Q
&=\frac{\beta}{N}
\left(\langle O_{xy}^2\rangle_0
-\langle O_{xy}\rangle_0^2\right).
\label{eq:quadrupolar_susceptibility}
\end{align}
Here, $\chi_Q\equiv\chi_{Q_{xy}}$ is the susceptibility per unit cell, $\beta=1/T$, and $k_{\rm B}=1$.
The brackets $\langle\cdots\rangle_0$ denote thermal averages at zero strain.
Quadrupolar fluctuations thus soften the shear modulus even when $\langle O_{xy}\rangle_0=0$.
The undistorted state remains locally stable against this shear mode for $c_{66}>0$.
At $c_{66}=0$, stability requires analysis of higher-order terms and strain-induced changes in the magnetic state.

The connection to transverse antiferromagnetic fluctuations becomes transparent in the collective approximation.
Writing $S_i^\alpha\simeq s_i\eta_\alpha$ for $\alpha=x,y$ gives $O_{xy}\simeq2N\eta_x\eta_y$.
For $\langle\eta_y\rangle=\langle\eta_x\eta_y\rangle=0$, substituting this approximation into Eq.~(\ref{eq:quadrupolar_susceptibility}) gives $\chi_Q\simeq4\beta N\langle\eta_x^2\eta_y^2\rangle$.
Neglecting correlations between $\eta_x^2$ and $\eta_y^2$, we approximate $\langle\eta_x^2\eta_y^2\rangle \simeq\langle\eta_x^2\rangle\langle\eta_y^2\rangle$ and obtain
\begin{equation}
\chi_Q\simeq4\langle\eta_x^2\rangle\chi_{\Gamma_2},
\qquad
\chi_{\Gamma_2}=\beta N\langle\eta_y^2\rangle.
\label{eq:relation}
\end{equation}
Here, $\chi_{\Gamma_2}$ denotes the susceptibility of the transverse staggered component $\eta_y$.
Corrections arise from these correlations and from spatially nonuniform fluctuations of $s_i{\bm S}_i$.
Thus, the ordered longitudinal component enables transverse staggered fluctuations to contribute to the uniform quadrupolar response.

In the zero-field, low-temperature limit, a coherent rotation of all spins by a small angle $\theta$ leaves the exchange energy unchanged but costs an anisotropy energy $E(\theta)-E(0)\simeq2ND\theta^2$ and $O_{xy}\simeq2N\theta$.
Equipartition yields $\langle\theta^2\rangle\simeq T/(4ND)$, hence
\begin{equation}
\chi_{\Gamma_2}\simeq\frac{1}{4D},
\qquad
\chi_Q\simeq\frac{1}{D}.
\end{equation}
Weak anisotropy therefore allows a large quadrupolar susceptibility even when exchange sustains a nearly saturated staggered moment.

At zero field, an exact relation can be derived by considering the generator of a uniform spin rotation, $\mathcal D=\sum_i\partial_{\theta_i}$.
Since the exchange energy is invariant under a uniform rotation, we obtain $\mathcal D{\cal H}_0=2DO_{xy}$ and $\mathcal D O_{xy}=\sum_i[(S_i^x)^2-(S_i^y)^2]$.
Integration by parts over the periodic spin angles gives $\langle\mathcal D O_{xy}\rangle=\beta\langle O_{xy}\mathcal D{\cal H}_0\rangle$.
Using $\langle O_{xy}\rangle=0$ by reflection symmetry, we obtain
\begin{equation}
\chi_Q=\frac{q_2}{D},
\qquad
q_2=\frac{1}{2N}
\left\langle\sum_i
\left[(S_i^x)^2-(S_i^y)^2\right]\right\rangle.
\label{eq:ward}
\end{equation}
For $D>0$, this identity holds for the full finite-size model, including spatially nonuniform fluctuations.
It recovers $\chi_Q\simeq1/D$ in the low-temperature limit, where $q_2\simeq1$.
At fixed finite size and nonzero temperature, $q_2$ vanishes linearly with $D$ as $D\to0$, leaving $\chi_Q$ finite.
Here, $q_2$ measures the local preference for the $x$ over the $y$ direction and differs from $\langle\eta_x^2\rangle$, which also reflects intersite correlations.
Equation~(\ref{eq:ward}) is an exact equilibrium constraint irrespective of antiferromagnetic ordering, whereas Eq.~(\ref{eq:relation}) describes the collective transverse contribution in the ordered phase.

We perform single-spin Metropolis Monte Carlo (MC) simulations~\cite{Metropolis1953} on lattices of $N=L^2$ unit cells with periodic boundary conditions.
We set $J_a=1$, $J_b=-0.3$, $J_{\rm AB}=0.5$, and $T=0.08$, with energies and the Zeeman parameter $H$ measured in units of $J_a$.
The main figures show results for $L=64$, averaged over five independently seeded runs.
We perform finite-size checks at $L=16$, 32, and 48 and estimate statistical uncertainties using block-based analysis~\cite{Flyvbjerg1989}.
These equilibrium simulations determine static susceptibilities.
Independent measurements of $\chi_Q$ and $q_2$ at $L=32$ confirm Eq.~(\ref{eq:ward}) within statistical uncertainty.

\begin{figure}[t]
\centering
\includegraphics[width=\columnwidth]{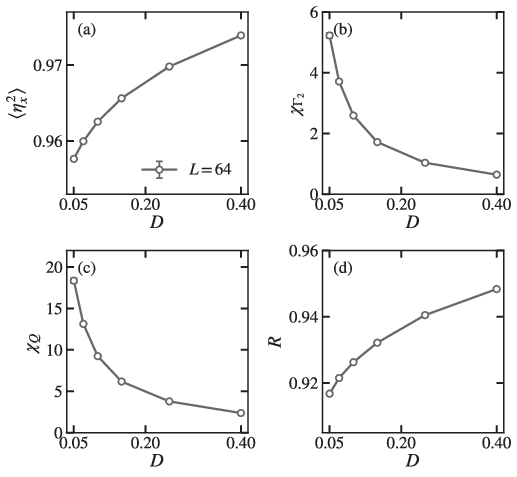}
\caption{
Anisotropy dependence of (a) the squared antiferromagnetic order parameter $\langle\eta_x^2\rangle$, (b) the transverse susceptibility $\chi_{\Gamma_2}$, (c) the quadrupolar susceptibility $\chi_Q$, and (d) the ratio $R=\chi_Q/[4\langle\eta_x^2\rangle\chi_{\Gamma_2}]$ at zero field, $T=0.08$, and $L=64$.
Error bars are smaller than the symbol size.
}
\label{fig:D}
\end{figure}

Figure~\ref{fig:D} summarizes the anisotropy dependence at zero magnetic field.
As $D$ decreases from $0.4$ to $0.05$, $\langle\eta_x^2\rangle$ decreases only from $0.974$ to $0.958$ [Fig.~\ref{fig:D}(a)], whereas $\chi_{\Gamma_2}$ increases from $0.64$ to $5.22$ [Fig.~\ref{fig:D}(b)] and $\chi_Q$ from $2.37$ to $18.35$ [Fig.~\ref{fig:D}(c)].
The nearly eightfold enhancement of $\chi_Q$ thus occurs with less than a two-percent reduction in the squared antiferromagnetic order parameter.
To assess Eq.~(\ref{eq:relation}), Fig.~\ref{fig:D}(d) shows the ratio $R=\chi_Q/[4\langle\eta_x^2\rangle\chi_{\Gamma_2}]$.
The values $R\simeq0.92$--$0.95$ are consistent with collective transverse fluctuations providing the dominant contribution, with modest corrections to the approximation.
The deviation from unity may reflect correlations between $\eta_x^2$ and $\eta_y^2$, spatially nonuniform fluctuations, or both; their individual contributions are not resolved here.
The persistence of strong antiferromagnetic order applies to the finite-anisotropy range studied here and does not imply finite-temperature long-range order in the two-dimensional isotropic limit~\cite{Mermin_PhysRevLett.17.1133}.

\begin{figure}[t]
\centering
\includegraphics[width=\columnwidth]{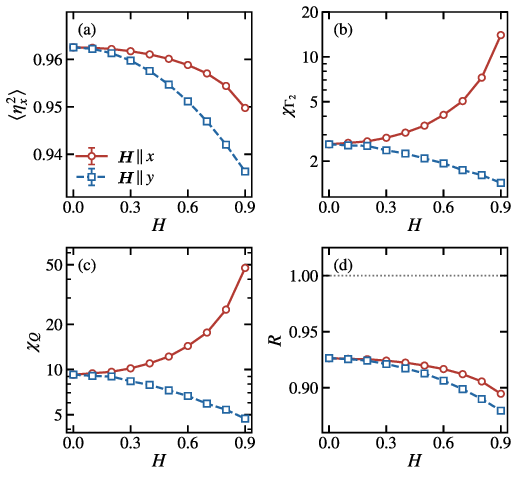}
\caption{(Color online) 
Magnetic-field dependence for fields parallel (${\bm H}\parallel x$) and perpendicular (${\bm H}\parallel y$) to the ordered moments at $L=64$, $D=0.1$, and $T=0.08$.
Panels (a)--(d) show the same observables as Fig.~\ref{fig:D}.
Both field directions are shown over $0\leq H\leq0.9$, where the order remains predominantly along $x$.
Panels (b) and (c) use logarithmic vertical scales.
Error bars are smaller than the symbol size.
}
\label{fig:field}
\end{figure}

Figure~\ref{fig:field} compares the responses to magnetic fields parallel (${\bm H}\parallel x$) and perpendicular (${\bm H}\parallel y$) to the ordered moments within the same predominantly $x$-ordered regime.
The antiferromagnetic order remains robust: at $H=0.9$, $\langle\eta_x^2\rangle$ is $0.950$ and $0.936$ for the two field directions, respectively [Fig.~\ref{fig:field}(a)].
By contrast, the transverse susceptibility $\chi_{\Gamma_2}$ is enhanced by the parallel field and suppressed by the perpendicular field [Fig.~\ref{fig:field}(b)].
The quadrupolar susceptibility shows the same contrast, reaching $\chi_Q=47.6$ and $4.71$, respectively, compared with $9.25$ at zero field [Fig.~\ref{fig:field}(c)].
The two field directions thus produce an approximately tenfold difference in $\chi_Q$ without a comparable change in the squared order parameter.
Figure~\ref{fig:field}(d) shows the corresponding ratio $R$, tracking the accuracy of Eq.~(\ref{eq:relation})
under an applied field. 
For fixed $g$ and $c_{66}^{(0)}$, these results imply enhanced shear softening for the parallel field and reduced softening for the perpendicular field. 
Possible field dependence of the magnetoelastic coupling and the bare elastic modulus is not included in the model.

To understand the field-direction dependence, we write ${\bm S}_i={\bm m}+s_i{\bm l}$, with ${\bm l}=\sqrt{1-u^2}(\cos\theta,\sin\theta)$ and ${\bm m}=u(-\sin\theta,\cos\theta)$. 
The energy per spin is given, up to a constant, by
\begin{align}
e(u,\theta) = D\sin^2\theta &+({\cal J}+D\cos2\theta)u^2 \cr
 &- (H_y\cos\theta-H_x\sin\theta) u,
\end{align}
where ${\cal J}=2J_a+J_{\rm AB}$.
Minimizing the energy $e(u,\theta)$ over the canting $u$ for $|u|<1$ gives the effective energy per spin
\begin{equation}
e_{\rm eff}(\theta)
=D\sin^2\theta
-\frac{(H_y\cos\theta-H_x\sin\theta)^2}
{4({\cal J}+D\cos2\theta)}.
\label{eq:energy}
\end{equation}
The rotational stiffness per unit cell, $\kappa_\perp=2e_{\rm eff}''(0)$, is
\begin{align}
\kappa_\perp^{(x)}
&=4D-\frac{H_x^2}{{\cal J}+D},
\nonumber\\
\kappa_\perp^{(y)}
&=4D+\frac{H_y^2({\cal J}-D)}
{({\cal J}+D)^2}.
\label{eq:stiff}
\end{align}
For ${\cal J}>D$, parallel and perpendicular fields thus soften and stiffen the rotation, respectively.
This behavior reflects the tendency of antiferromagnetic moments to align perpendicular to the magnetic field to gain Zeeman energy through canting.
The parallel field therefore competes with the easy-axis anisotropy, whereas the perpendicular field reinforces it.

For a longitudinal field, the zero-temperature energies of the $x$- and $y$-oriented states cross at
$H_{\rm sf}^{(0)}=2\sqrt{D({\cal J}-D)}$, whereas the $x$-oriented branch loses local stability at $H_{\rm sp}^{(0)}=2\sqrt{D({\cal J}+D)}$ for $0<D<{\cal J}/2$.
These distinct fields reflect the first-order nature of the spin-flop transition~\cite{Bogdanov2007}.
For $D=0.1$, they are approximately $0.980$ and $1.020$, respectively.
In the zero-temperature analysis, the vanishing rotational stiffness marks the loss of local stability of the $x$-oriented state, not the equilibrium spin-flop transition.

The frequency dependence of the softening requires dynamical information beyond equilibrium MC.
Linear-response theory~\cite{Kubo1957,Callen1951} gives
\begin{equation}
c_{66}(\omega)
=c_{66}^{(0)}-\frac{g^2}{v_0}\chi_Q^{\rm ret}(\omega),
\label{eq:dynamic}
\end{equation}
where $\delta\langle O_{xy}\rangle(\omega)/N=\chi_Q^{\rm ret}(\omega)h_Q(\omega)$ for a perturbation $-h_QO_{xy}$.
Two illustrative dynamical regimes give different frequency dependence.
A single-time relaxational response, $\chi_Q^{\rm ret}(\omega)=\chi_Q(0)/(1-i\omega\tau)$, produces decreasing softening with increasing frequency~\cite{Hohenberg1977}.
By contrast, a sufficiently weakly damped resonance can enhance the softening as the frequency approaches the resonance from below.
Such behavior may involve antiferromagnetic dynamics~\cite{Kamra2018} and spin--lattice hybridization~\cite{Kittel_PhysRev.110.836, Ma_PhysRevLett.133.246604}.
The present MC calculations determine the equilibrium susceptibility but do not distinguish these dynamical regimes or determine their characteristic time scales.

Here, ``quadrupolar'' refers to the time-even ${\rm B}_{1g}$ symmetry of a classical spin bilinear.
For a quantum spin $1/2$, $\{\hat S^x,\hat S^y\}/2=0$ and $(\hat S^y)^2=1/4$ in units of $\hbar=1$.
A microscopic description therefore requires alternative sources of anisotropy and strain-coupled operators, such as bond bilinears or orbital contributions.
Our mechanism concerns quadrupolar-symmetry fluctuations rather than independent on-site electronic quadrupoles or static spin-nematic order~\cite{tsunetsugu2006spin,Lauchli_PhysRevLett.97.087205,Nic_PhysRevLett.96.027213}.

Our fixed-temperature calculations establish this mechanism within the ordered phase but do not describe its evolution through the N\'eel transition.
The preservation of the parent structural point-group constraints on uniform time-even responses refers to zero external field; finite-field responses must instead respect the symmetry compatible with the applied field.
A magnetic field may induce a lattice distortion at ${\bm Q}$ through symmetry-allowed couplings of the form $H_\alpha\eta_x({\bm Q})u_\lambda(-{\bm Q})$, which are not considered in the present model.
Nevertheless, for both field directions studied here, a remaining symmetry reverses $\varepsilon_{xy}$, ensuring that the zero-shear state remains a stationary point.
Combined elastic, transverse magnetic, and structural measurements could test whether enhanced transverse fluctuations coexist with robust antiferromagnetic order and the absence of a shear distortion.

In summary, we have shown that antiferromagnetic order couples transverse spin fluctuations to a uniform, time-even quadrupolar channel, enabling shear elasticity to probe these fluctuations without a reduction of the structural point-group symmetry at zero field. 
The quadrupolar susceptibility is enhanced by weaker easy-axis anisotropy and by a field parallel to the ordered moments, but suppressed by a perpendicular field, while antiferromagnetic order remains robust.
This mechanism produces shear softening without requiring independent quadrupolar order. 
Its frequency dependence requires dynamical information beyond the present equilibrium MC description.

\begin{acknowledgments}
The authors thank T. Yanagisawa for fruitful discussions that motivated the present study.
This research was supported by JSPS KAKENHI Grant Numbers JP22H00101, JP23H04869, JP26K17075, JP26H00618, and JP26K22277, and by JST CREST (JPMJCR23O4 and JPMJCR2641) and JST FOREST (JPMJFR2366).
\end{acknowledgments}
\bibliographystyle{jpsj}
\bibliography{references}
\end{document}